\documentclass[a4paper,11pt,onecolumn]{article}
\usepackage{bbm}
\usepackage{geometry}
\usepackage{fancyhdr}
\usepackage{fancyvrb}
\usepackage{fancybox}
\usepackage{amsmath,amsfonts,amssymb,amscd,graphicx,amsthm,mathtools}
\usepackage{tikz-cd,tikz}
\usepackage{subfigure}
\usepackage{indentfirst}
\usepackage{bm,zref}
\usepackage{multicol}
\usepackage{mathdots}
\usepackage{abstract}
\usepackage{anysize}
\usepackage{hyperref}
\usepackage{listings}
\usepackage{color}
\usepackage{units}
\usepackage{tabularx}
\usepackage{mathrsfs}
\usepackage{datetime2}
\usepackage[all]{xy}
\usepackage{authblk}

       \font\tenmsb=msbm10
       \font\sevenmsb=msbm7
       \font\fivemsb=msbm5
       \catcode`\@=11
       \ifx\amstexloaded@\relax\catcode`\@=\active
       \endinput\else\let\amstexloaded@\relax\fi
       \def\spaces@{\space\space\space\space\space}
       \def\spaces@@{\spaces@\spaces@\spaces@\spaces@\spaces@}
       \def\space@.{\futurelet\space@\relax}
       \space@. %
       \def\Err@#1{\errhelp\defaulthelp@\errmessage{AmS-TeX error: #1}}
       \def\relaxnext@{\let\next\relax}
       \def\accentfam@{7}
       \def\noaccents@{\def\accentfam@{0}}

       \def\Cal{\relaxnext@\ifmmode\let\next\Cal@\else
       \def\next{\Err@{Use \string\Cal\space only in math mode}}\fi\next}
       \def\Cal@#1{{\Cal@@{#1}}}
       \def\Cal@@#1{\noaccents@\fam\tw@#1}

       \def\Bbb{\relaxnext@\ifmmode\let\next\Bbb@\else
       \def\next{\Err@{Use \string\Bbb\space only in math mode}}\fi\next}
       \def\Bbb@#1{{\Bbb@@{#1}}}
       \def\Bbb@@#1{\noaccents@\fam\msbfam#1}

       \newfam\msbfam
       \textfont\msbfam=\tenmsb
       \scriptfont\msbfam=\sevenmsb
       \scriptscriptfont\msbfam=\fivemsb

\def\notin{ \in \! \!\!\!\!\!  / }

\def\Z{\mathbb{Z}}
\def\R{\mathbb{R}}
\def\C{\mathbb{C}}

\def\H{\mathbb{H}}

\newtheorem{Theorem}{Theorem}[section]
\newtheorem{Proposition}[Theorem]{Proposition}
\newtheorem{Lemma}[Theorem]{Lemma}
\newtheorem{Corollary}[Theorem]{Corollary}

\newtheorem{Remark}[Theorem]{Remark}
\newtheorem{Definition}[Theorem]{Definition}

\newtheorem*{thmA}{Theorem A}
\newtheorem*{thmB}{Theorem B}

\@addtoreset{equation}{section}

\newcommand{\datestamp}{{\small{File:\;\hbox{\tt\jobname.tex}
\; \DTMnow}}}

\newcommand{\FNS}{F^\mathrm{NS}}
\newcommand{\WFNS}{\widetilde{F}^\mathrm{NS}}
\newcommand{\FREF}{F^\mathrm{ref}}

\DeclarePairedDelimiter{\abs}{\lvert}{\rvert}

\newcounter{parage}[section]

\def\BB{\mathscr{B}}
\def\SS{\mathscr{S}}
\def\LL{\mathscr{L}}

\def\ve{\epsilon}

\def\th{\theta}

\def\om{\omega}

\def\pt{\partial}

\newcommand\Li{\operatorname{Li}}

\newcommand{\f}{\frac}
\DeclareMathOperator{\sing}{sing}
\newcommand{\defeq}{\coloneqq} 
\newcommand{\DDE}{%
  {{\Delta}} \hspace{-.6em}
  \raisebox{.37ex}{\resizebox{.6ex}{!}{$\mathrm{/}$}}
  \hspace{.4em} {}
}

\begin{document}
\setlength{\columnsep}{5pt}
\title{Resurgence Analysis of NS Free Energy for Resolved Conifold}

\author[1]{Yong LI\thanks{Email: liyongmath@qq.com}}
\author[2, 3]{Shanzhong SUN\thanks{Email: sunsz@cnu.edu.cn}}
\author[4]{Ke ZHANG \thanks{Email: ke-zhang23@mails.tsinghua.edu.cn}}
\author[4]{Zhengyu ZONG \thanks{Email: zyzong@mail.tsinghua.edu.cn}}

\affil[1]{School of Computer and Information Engineering, Shanxi Technology and Business University, Taiyuan 030062, Shanxi, P. R. China}
\affil[2]{Department of Mathematics, Capital Normal University, Beijing 100048 P. R. China}
\affil[3]{Academy for Multidisciplinary Studies, Capital Normal University, Beijing 100048, P. R. China}
\affil[4]{Department of Mathematical Sciences, Tsinghua University, Haidian District, Beijing
100084, P. R. China}

\date{}

\maketitle

\begin{abstract}
We present a resurgence analysis of the refined topological-string free energy for the resolved conifold in the Nekrasov–Shatashvili (NS) limit, incorporating a conjectural parameter $x$, based on Écalle’s resurgence theory. Following the framework introduced by Alim, Hollands and Tulli to relate formal free energies with analytic functions, we derive the Borel sum with parameter $x$. Furthermore, we employ alien calculus to extract the information on singularities, thereby yielding the corresponding Stokes jumps and characterizing the asymptotic behavior as the summation direction approaches the limiting Stokes ray. Finally, these results are applied to the study of the one-legged orbifold topological vertex in refined Gromov–Witten theory established by Yu and Zong, providing the corresponding resurgent structures.

\end{abstract}

\bigskip
{\small Key Words: refined topological-string free energy, resolved conifold, Nekrasov–Shatashvili limit, resurgence theory, Borel sum, alien calculus.\footnote{\datestamp}}

\tableofcontents

\section{Introduction}

\subsection{Historical background and motivations}

The development of refined topological string theory was driven by two key motivations. On the one hand, Gopakumar and Vafa \cite{GopakumarVafaI,GopakumarVafaII} interpreted topological string amplitudes as spin-weighted counts of five-dimensional BPS states, providing a physical foundation for refining topological strings by retaining richer information about left and right spins. On the other hand, Nekrasov's two-parameter instanton partition function necessitated generalizing topological strings to a general $\Omega$-background \cite{Nekrasov2003}.

The progress on the refined Gromov–Witten theory \cite{BriniSchuler} is closely related to the refinement of topological string theory and the underlying BPS-state interpretation of Gromov–Witten invariants. The Gopakumar–Vafa proposal of topological string amplitudes in terms of five-dimensional BPS states naturally leads to a refinement that encodes the information of the full $SU(2)_L\times SU(2)_R$ spin content of these states. It was subsequently used in the study of the refined topological vertex formalism of Iqbal, Kozçaz and Vafa \cite{IqbalKozcazVafa}, which provides an effective algorithm for computing refined topological string amplitudes on toric Calabi–Yau threefolds. From the mathematical point of view, constructions based on orbifold Gromov–Witten theory, virtual localization and refined vertex techniques have progressively extended this framework to more general geometries, including toric Calabi–Yau $3$-orbifolds \cite{BriniSchuler,YuZong}. 

A distinguished specialization is the Nekrasov–Shatashvili (NS) limit, in which one deformation parameter tends to zero while the other remains finite. Originating from the correspondence between supersymmetric gauge theories and quantum integrable systems \cite{NekrasovShatashvili}, this limit defines the free energy
\[
F^{\mathrm{NS}}(\epsilon,Q)
=
\lim_{\epsilon_2\to0}
\epsilon_2 F^{\mathrm{ref}}(\epsilon,\epsilon_2,Q),
\]
with the normalization here.{ The remaining parameter \(\epsilon\) plays a role of quantum deformation.} The resolved conifold
\[
X=\operatorname{Tot}\!\left(
\mathcal O_{\mathbb P^1}(-1)\oplus
\mathcal O_{\mathbb P^1}(-1)
\right),
\]
provides an explicit example to study the NS limit and its analytical properties. Its free energy also supplies basic building blocks for the refined partition functions considered in the current paper. 

The NS free energy is in general a formal Laurent series with divergent power-series part. Consequently, the perturbative coefficients do not by themselves specify a meaningful unique analytic function. The resurgence theory initiated by \'{E}calle \cite{Ecalle1981} provides an ideal framework for investigating the hidden information encoded in such expansions. After separating the finitely many non-positive powers of \(\epsilon\), one studies the analytic continuation and growth of the Borel transform. Borel–Laplace resummation provides analytic functions along the admissible directions in the Laplace plane, while the singularities in the Borel plane govern the Stokes structures. Furthermore, the alien derivative can be utilized to reveal the information encoded in these singularities and relate it to the Stokes automorphisms. 

For the resolved conifold, Alim, Hollands and Tulli \cite{AHT2023} established detailed relations among the NS free energies, finite-difference equations and resurgent structure. They determined the singularities of the relevant Borel transforms, constructed lateral Laplace transforms and identified Borel sums with non-perturbative analytic solutions. Their analysis also described Stokes phenomenon and limiting summation directions. 
Faddeev’s quantum dilogarithm plays an essential role in the story. 
Garoufalidis and Kashaev \cite{GK2021} identified the Borel sum of a formal solution to a linear difference equation with the quantum dilogarithm, obtained an explicit meromorphic Borel transform and derived its poles, residues and Stokes structures. Their proof combines explicit Borel-plane analysis with integral identities. Together with the work of Alim, Hollands and Tulli, these techniques provide the main technical basis for our treatment of the refined NS  topological string free energies. The use of alien calculus further merges the local singularity data into the Stokes automorphisms.

\subsubsection{Resurgence analysis for resolved conifold and local football}

In this paper, we give a systematic resurgence analysis of the NS free energy of the resolved conifold, together with its applications to refined Gromov–Witten theory of orbifold Calabi–Yau threefolds. Building upon the analytic framework of Alim, Hollands and Tulli \cite{AHT2023}, we extend the analysis to a one-parameter family of shifted NS free energies by introducing an additional parameter $x\in[0,1]$. We study the resurgence of this family in a unified way. We obtain explicit expressions for the Borel transforms and establish their analytic continuation and growth properties. Then we prove the Borel summability away from the singular directions. Furthermore, we determine the complete logarithmic singularity structure of the Borel transforms, compute the associated alien derivatives and derive explicit Stokes automorphisms and discontinuity formulas. We also clarify the relation between the resulting Borel sums and the distinguished non-perturbative analytic solutions studied in \cite{AHT2023}, including their limiting behavior at the endpoints of the parameter interval.

As a geometric application, we study the resurgence property of the refined partition functions of local football orbifolds constructed from the one-leg orbifold topological vertex in \cite{YuZong} by Yu and the fourth author. The factorization of these partition functions into finitely many shifted resolved-conifold contributions allows us to determine their resurgent structures explicitly, including their Borel singularities and Stokes jumps. These results provide a concrete connection between resurgence theory and refined orbifold Gromov–Witten theory, and offer an analytic framework for investigating non-perturbative structures in refined enumerative geometry.

\subsection{Statement of the main results}

We determine the resurgent structure of the family of NS free energies considered here and apply the resulting Borel and Stokes data to these refined generating functions. In particular, we retain the parameter-dependent shifts
\[
F^{\mathrm{NS}}\!\left(
\epsilon,
t+\left(x-\frac12\right)\check\epsilon
\right),
\qquad
\check\epsilon=\frac{\epsilon}{2\pi},
\qquad x\in[0,1].
\]
The value \(x=\tfrac12\) recovers the unshifted free energy. Keeping \(x\) explicit allows these expressions to be treated within a common analysis and makes their dependence on the shift visible in the Borel and Stokes formulas.

Our main results describe the singularity structure of the Borel transform, establish the growth estimates required for  the Borel–Laplace resummation, and derive explicit integral representations for the corresponding Borel sums.
We compute the alien derivatives and the associated Stokes automorphisms. 
Recall that $\WFNS(\ve,t)$ denotes the formal Laurent expansion
at $\ve=0$ of the resolved-conifold NS generating function
\eqref{eqFNS}, which contains only nonzero curve degrees, with
$Q=e^{2\pi i t}$.

\begin{thmA}
For the formal Laurent series \begin{equation}
\begin{split}
\WFNS(\ve,t+(x-1/2)\check\ve)
    =&-\f{1}{2\pi \check\ve}\Li_3(Q)-i(x-1/2)\Li_2(Q)\\
    &\qquad-\f{1}{2\pi}\sum_{n=2}^\infty \pt_t^n\Li_3(Q)\check{\ve}^{n-1}\f{B_n(x)}{n!}
\end{split}    
\end{equation} 
there exist the following resurgence structures:
\begin{enumerate}
  \item Let $\operatorname{Im}(t)>0$ and $x\in[0,1]$, and consider the
following rays in the Borel $\zeta$-plane:
\[
    \ell_k\defeq
    2\pi i(t+k)\cdot\mathbb{R}_{<0},\, k\in\mathbb{Z},
    \quad
    \ell_\infty
    :=
    i\mathbb{R}_{<0}.
\]
For any ray
$\rho=e^{i\theta}\mathbb{R}_{>0}$ satisfying
$
    \rho\neq\pm\ell_k
$ for all $k\in\mathbb{Z}$, and
$
    \rho\neq\pm\ell_\infty,
$
the formal Laurent series 
$
\WFNS(\ve,t+(x-1/2)\check\ve)
$
is Borel summable
in the direction $\rho$ and its Borel sum
\begin{equation}
\begin{split}
\FNS_\rho(\ve,t+(x-1/2)\check{\ve})
    =-\f{1}{2\pi \check\ve}\Li_3(Q)&-i(x-1/2)\Li_2(Q)\\
    &+\int_\rho d\zeta e^{-\zeta/{\check\ve}}G(\zeta,t,x),
\end{split} 
\end{equation}
is holomorphic 
in \(\check\ve\) on the open half-plane
$
\mathbb{H}_\rho=\left\{
\check\ve\in\mathbb{C}
\;\middle|\;
\operatorname{Re}\left(e^{i\theta}\check\ve^{-1}\right)>0
\right\},$ where
\begin{equation}
    G(\zeta, t, x)=\f{1}{2\pi} \sum_{m\geqslant 1}\Big(\f{e^{2\pi i xm}}{m^2}
     \Li_1(e^{2\pi it+\zeta/m})+\f{e^{-2\pi i xm}}{m^2} \Li_1(e^{2\pi it-\zeta/m})\Big).
\end{equation}
  \item The formal Laurent series $\WFNS(\ve,t+(x-1/2)\check{\ve})$
  is resurgent. The singularities of $G(\zeta,t,x)$ are logarithmic
and occur precisely at
\[
\zeta=\pm 2\pi i m(t+k),
\qquad m\geq 1,\quad k\in\Z.
\]
   Its alien derivatives are given by
  \begin{equation}
    \Delta_{\pm m\cdot 2\pi i(t+k)} \WFNS(\ve,t+(x-1/2)\check{\ve})= -i\f{e^{\mp 2\pi i xm}}{m^2}\check\ve.
  \end{equation}
  \item The Stokes automorphism in the direction $\th_\pm\equiv\arg\big(\mp 2\pi i(t+k)\big)\pmod{2\pi}$ is given by
  \begin{equation}
    \FNS_{\pm \rho}(\ve,t+(x-1/2)\check{\ve})-\FNS_{\pm \rho'}(\ve,t+(x-1/2)\check{\ve})=-i\check\ve \Li_2(e^{\pm 2\pi ix\pm 2\pi i(t+k)/\check\ve}),
  \end{equation}
  which is holomorphic on $\H_{\pm\rho}\cap\H_{\pm \rho'}$,
  where \(\pm\rho\) lies immediately to the right of the Stokes direction
\(\theta_\pm\), while \(\pm\rho'\) lies immediately to its left.
\end{enumerate}
\end{thmA}

We also relate distinguished Borel sums to the analytic expressions appearing in \cite{AHT2023}.
The proofs adapt the methods of \cite{AHT2023,GK2021} and use the general alien calculus,
 following the exposition of the first author, Sauzin and the second author \cite{LSS2026}.

A geometric application of the above results is the study of the refined partition functions of local football orbifolds constructed from the one-leg orbifold topological vertex in [26]. We first rewrite the generating function of the refined Gromov-Witten invariants of the local football in terms of $ F^{\mathrm{ref}}
 \left(\ve_1,\ve_2,
 t+\frac{\log W_{k,l}}{2\pi\mathrm{i}}\right)$ in \eqref{eqn:football-conifold}, where $F^{\mathrm{ref}}$ is the generating function of the refined Gromov-Witten invariants of the resolved conifold and $W_{k,l}$ is given in Equation \eqref{eq:Wkl-definition}. Then the NS limit is reduced to the study of $\WFNS\left(\ve,t+\f{\log W_{k,l}}{2\pi i}\right)$ which is given in the following theorem:
 
\begin{thmB}
For the formal Laurent series \begin{equation}
   \WFNS\left(\ve,t+\f{\log W_{k,l}}{2\pi i}\right)=
   -\f{1}{2\pi \check\ve}\Li_3(QW_{k,l})-\f{1}{2\pi}\sum_{n=2}^\infty \pt_t^n\Li_3(QW_{k,l})\check{\ve}^{n-1}\f{B_n(\tfrac12)}{n!}
\end{equation} with $W_{k,l}$ given in \eqref{eq:Wkl-definition}, there exist the following resurgence structures:
\begin{enumerate}
  \item Let $\operatorname{Im}\left(t+\f{\log W_{k,l}}{2\pi i}\right)>0$. Let $\ell_r\defeq\R_{<0}\cdot \big(2\pi i(t+r)+\log W_{k,l}\big)$ for $r\in \Z$ and $\ell_\infty\defeq i\R_{<0}$.
  Then for any ray $\rho $ from $0$ to $\infty$ along some direction distinct from those in $\{\pm \ell_r\}_{r\in \Z}\cup \{\pm \ell_\infty\} $, the formal Laurent series $\WFNS\left(\ve,t+\f{\log W_{k,l}}{2\pi i}\right)$ is Borel summable with Borel sum:
\begin{equation}
  \FNS_\rho(\ve, t+\f{\log W_{k,l}}{2\pi i})=-\f{1}{2\pi \check\ve}\Li_3(Q\cdot W_{k,l})+\int_\rho d\zeta e^{-\zeta/\check\ve}G(\zeta,t+\f{\log W_{k,l}}{2\pi i})
\end{equation}
for $\check\ve \in\H_\rho$ where
\[
G\big(\zeta, t+\f{\log W_{k,l}}{2\pi i}\big)=
\f{1}{4\pi} \sum_{m\in \Z-\{0\}}\f{(-1)^m}{m^2}\big(\Li_1(Q W_{k,l}e^{\zeta/m})+\Li_1(Q W_{k,l}e^{-\zeta/m})\big).
\]
\item The formal Laurent series $\WFNS\left(\ve,t+\f{\log W_{k,l}}{2\pi i}\right)$
  is resurgent. The singularities of $G(\zeta,t+\f{\log W_{k,l}}{2\pi i})$ are logarithmic
and occur precisely at
\[
\zeta=\pm m\cdot (2\pi i(t+r)+\log W_{k,l}),
\qquad m\geq 1,\quad r\in\Z.
\]
   and its alien derivatives are given by
  \begin{equation}
  \Delta_{\pm m\cdot (2\pi i(t+r)+\log W_{k,l})}
  \WFNS\left(\ve,t+\f{\log W_{k,l}}{2\pi i}\right)
   =-i\f{(-1)^m}{m^2}\check\ve.
  \end{equation}
\item The Stokes structure in the direction $\th_\pm\equiv\arg\big(\mp (2\pi i(t+r)+\log W_{k,l})\big)\pmod{2\pi}$ is given by
  \begin{equation}
  \begin{split}
    \FNS_{\pm \rho}(\ve,t+\f{\log W_{k,l}}{2\pi i})-\FNS_{\pm \rho'}(\ve,&t+\f{\log W_{k,l}}{2\pi i})\\
    &=-i\check\ve \Li_2(-e^{\pm \big(2\pi i(t+r)+\log W_{k,l}\big)\big/\check\ve}),
    \end{split}
  \end{equation}
  which is holomorphic on $\H_{\pm\rho}\cap\H_{\pm \rho'}$.
\end{enumerate}
\end{thmB}

\subsection{Overview of the paper}

The paper is organized as follows. 
Section 2 is devoted to the essential concepts of Borel–Laplace summation and alien derivatives  in resurgence theory and the NS topological-string free energy. 
Section 3 is the main body of the paper where we establish the resurgence structure of the NS free energy such as Borel summability and Stokes formulas, and connect these results with those in Ref. \cite{AHT2023}.
In Section 4 these results are applied to the refined Gromov–Witten generating functions obtained from the one-leg orbifold vertex.
 \subsection{Use of AI}

We just used AI tools to help write parts of the Introduction and some background material in Section $2$. AI tools were not used for any mathematical derivations or proofs.

\subsection*{Acknowledgment}

The second author is partially supported by the National Key R\&D
Program of China (2020YFA 0713300), NSFC (Nos. 12171327, 12261131498).
The fourth author is partially supported by NSFC grant No. 11701315 and the Natural Science Foundation of Beijing, China grant No. 1252008.

\section{NS Free Energy and Resurgence Theory}
\label{sec:preliminaries}

In this section, we review the topological-string free energies, their
refinement, and the Nekrasov--Shatashvili limit. Then we introduce the
Borel-Laplace resummation procedure and fix the alien-calculus
conventions used below. Throughout the paper, $X$ denotes a
noncompact Calabi-Yau threefold. Unless otherwise stated, we restrict
to contributions from nonconstant maps.

\subsection{Topological-string free energy}
\label{subsec:topological-free-energies}

For $\beta\in H_2(X,\mathbb Z)_{\mathrm{eff}}$, let
$\overline{\mathcal M}_{g,n}(X,\beta)$ denote the moduli stack of
genus-$g$, $n$-pointed stable maps to $X$ of degree $\beta$.
It carries a virtual fundamental class of complex dimension $n$
\cite{KontsevichManin, BehrendGW, BehrendFantechi}.
Let $\operatorname{ev}_i$ be evaluation at the $i$-th marking and
$\psi_i=c_1(L_i)$ the cotangent-line class.
For $a_i\in\mathbb Z_{\geq0}$ and $\gamma_i\in H^\bullet(X,\mathbb Q)$,
the descendant Gromov--Witten invariant is
\begin{equation*}
 \left\langle\prod_{i=1}^n\tau_{a_i}(\gamma_i)\right\rangle^X_{g,\beta}
 :=
 \int_{[\overline{\mathcal M}_{g,n}(X,\beta)]^{\mathrm{vir}}}
 \prod_{i=1}^n\psi_i^{a_i}\operatorname{ev}_i^*(\gamma_i),
 \label{eq:descendant-GW-definition}
\end{equation*}
with integrand of total complex degree $n$.

For $n=0$ and $\beta\neq0$, the connected primary invariant is
\begin{equation}
 N^{\mathrm{GW}}_{g,\beta}
 :=\int_{[\overline{\mathcal M}_{g,0}(X,\beta)]^{\mathrm{vir}}}1
 \in\mathbb Q.
 \label{eq:primary-GW-definition}
\end{equation}
Because $X$ is noncompact, this degree is used only when the relevant
moduli space, or the support of its virtual class, is proper. If a
torus $T$ acts on $X$ and the fixed locus is proper, the local
invariant is instead defined equivariantly by
\begin{equation}
 N^{\mathrm{GW},T}_{g,\beta}
 :=
 \int_{[\overline{\mathcal M}_{g,0}(X,\beta)^T]^{\mathrm{vir}}}
 \frac{1}{e_T(N^{\mathrm{vir}})}
 \in\operatorname{Frac}H_T^\bullet(\mathrm{pt}),
 \label{eq:equivariant-GW-definition}
\end{equation}
where $N^{\mathrm{vir}}$ is the virtual normal bundle
\cite{GraberPandharipande}. Below, $N^{\mathrm{GW}}_{g,\beta}$
denotes whichever of \eqref{eq:primary-GW-definition} or
\eqref{eq:equivariant-GW-definition} applies.

Let $t$ denote the complexified K\"ahler parameter and set
\begin{equation*}
 Q^\beta:=\exp\bigl(2\pi\mathrm{i}\langle t,\beta\rangle\bigr).
\end{equation*}
The nonzero-degree genus-$g$ potential and the connected free energy are
\begin{equation}
 \widetilde F_g(t)
 :=\sum_{0\neq\beta\in H_2(X,\mathbb Z)_{\mathrm{eff}}}
 N^{\mathrm{GW}}_{g,\beta}Q^\beta,
 \qquad
 F^{\mathrm{top}}(\lambda,t)
 :=\sum_{g\geq0}\lambda^{2g-2}F_g(t),
 \label{eq:GW-generating-functions}
\end{equation}
where $F_g=F_{g, \beta=0}+\widetilde F_g$. The nonzero-degree part is
$\widetilde F^{\mathrm{top}}=\sum_{g\geq0}\lambda^{2g-2}\widetilde F_g$.
The disconnected partition function
\cite{KontsevichManin,AganagicKlemmMarinoVafa} is
\begin{equation}
 Z^{\mathrm{top}}(\lambda,t)
 :=\exp\bigl(F^{\mathrm{top}}(\lambda,t)\bigr).
 \label{eq:GW-partition-function}
\end{equation}

The Gopakumar--Vafa multicover proposal reorganizes the rational
Gromov--Witten invariants in terms of integral BPS multiplicities
$n_g^\beta$ as follows
\cite{GopakumarVafaI,GopakumarVafaII}:
\begin{equation}
 \widetilde F^{\mathrm{top}}(\lambda,t)
 =\sum_{\beta>0}\sum_{g\geq0}\sum_{k\geq1}
 \frac{n_g^\beta}{k}
 \left(2\sin\frac{k\lambda}{2}\right)^{2g-2}Q^{k\beta}.
 \label{eq:GV-multicover}
\end{equation}
Here $k$ is the multicover index, and $\beta$ runs over all
nonzero effective curve classes. In genus zero,
\begin{equation}
 \widetilde F_0(t)=\sum_{\beta>0}n_0^\beta\operatorname{Li}_3(Q^\beta).
\end{equation}
We work in the nonzero-degree sector.

\subsection{Refinement and the Nekrasov-Shatashvili limit}
\label{subsec:NS-limit}

Following \cite[Sec.~2]{BriniSchuler}, we apply the refined
Gromov--Witten construction to the resolved conifold $X$ defined
in \eqref{eq:resolved-conifold-geometry}. Let complex torus
$T\cong(\mathbb C^*)^2$ act trivially on the base $\mathbb P^1$
and with weights $\epsilon_1,\epsilon_2$ on the two
$\mathcal O_{\mathbb P^1}(-1)$ summands, where the equivariant parameters
$\epsilon_1,\epsilon_2$ are the first Chern classes of the coordinate
characters of $T$. The two affine factors of $\mathbb C^2$ carry
the inverse characters, with weights $-\epsilon_1,-\epsilon_2$.
The product action on $X\times\mathbb C^2$ preserves a
nowhere-vanishing holomorphic five-form, and the induced action
on the canonical bundle of $X$ is nontrivial. For $g\geq0$ and
$0\neq\beta\in H_2(X,\mathbb Z)_{\mathrm{eff}}$, stable maps to $X$
lie in its zero section, so $\overline{\mathcal M}_{g,0}(X,\beta)$
is proper. Consequently,
$\overline{\mathcal M}_{g,0}(X\times\mathbb C^2,\beta)^T$ is proper.
The refined Gromov--Witten invariant is defined by
virtual localization as
\begin{equation}
 N^{\epsilon_1,\epsilon_2}_{g,\beta}
 :=\int_{[\overline{\mathcal M}_{g,0}
 (X\times\mathbb C^2,\beta)^T]^{\mathrm{vir}}}
 \frac{1}{e_T(N^{\mathrm{vir}})}
 \in\operatorname{Frac}H_T^\bullet(\mathrm{pt}),
 \label{eq:refined-GW-definition}
\end{equation}
where $N^{\mathrm{vir}}$ is the virtual normal bundle of the fixed
locus. The moduli space has complex virtual dimension $2-2g$;
hence $N^{\epsilon_1,\epsilon_2}_{g,\beta}$ is homogeneous of degree
$2g-2$ in the equivariant parameters.

The free energy in nonzero curve degrees is
\begin{equation}
 F^{\mathrm{ref}}(\epsilon_1,\epsilon_2,t)
 :=\sum_{0\neq\beta\in H_2(X,\mathbb Z)_{\mathrm{eff}}}
   \sum_{g\geq0}
   N^{\mathrm{i}\epsilon_1,\mathrm{i}\epsilon_2}_{g,\beta}Q^\beta.
 \label{eq:refined-free-energy}
\end{equation}
The sum over $g$ is taken in the completion of the localized
equivariant coefficient ring graded by total equivariant degree.
The curve-degree sums and the exponential defining
$Z^{\mathrm{ref}}_{>0}$ are taken $Q$-adically.
The substitution $(\epsilon_1,\epsilon_2)\mapsto
(\mathrm{i}\epsilon_1,\mathrm{i}\epsilon_2)$ gives the trigonometric
normalization used below. The associated partition function is
\begin{equation}
 Z^{\mathrm{ref}}_{>0}(\epsilon_1,\epsilon_2,t)
 :=\exp\bigl(F^{\mathrm{ref}}(\epsilon_1,\epsilon_2,t)\bigr).
 \label{eq:refined-partition-function}
\end{equation}
Thus $F^{\mathrm{ref}}$ generates connected contributions, and its
exponential includes the disconnected maps with nonzero degree on
every connected component.

By \cite[Lem.~2.10]{BriniSchuler}, properness of
$\overline{\mathcal M}_{g,0}(X,\beta)$ implies that
$\epsilon_1\epsilon_2 N^{\epsilon_1,\epsilon_2}_{g,\beta}$
is a homogeneous polynomial of degree $2g$.
So $\epsilon_2F^{\mathrm{ref}}$ admits coefficientwise formal
specialization at $\epsilon_2=0$.
The NS free energy is defined to be
\begin{equation}
 F^{\mathrm{NS}}(\epsilon,t)
 :=\left.\lim_{\epsilon_2\to0}\epsilon_2
 F^{\mathrm{ref}}(\epsilon_1,\epsilon_2,t)
 \right|_{\epsilon_1=\epsilon}.
\end{equation}
Equivalently, it is the coefficient of $\epsilon_2^{-1}$ in
$\log Z^{\mathrm{ref}}_{>0}$ at $\epsilon_1=\epsilon$
\cite{NekrasovShatashvili}.

The resolved conifold is the noncompact Calabi--Yau threefold
\begin{equation}
 X
 :=\operatorname{Tot}_{\mathbb P^1}
 \left(\mathcal O_{\mathbb P^1}(-1)\oplus
       \mathcal O_{\mathbb P^1}(-1)\right).
 \label{eq:resolved-conifold-geometry}
\end{equation}
Contracting its zero section produces the ordinary double point
$\{xy-uv=0\}\subset\mathbb C^4$, and the exceptional $\mathbb P^1$ is
the compact curve measured by $Q$
\cite{CandelasDeLaOssa,BridgelandConifold}. For the action specified
above, \cite[Prop.~3.1]{BriniSchuler} gives the positive-degree free
energy in the trigonometric normalization (see also
\cite[Sec.~6.3]{YuZong}):
\[
    F^{\mathrm{ref}}
    (\epsilon_1,\epsilon_2,t)
    =
    -
    \sum_{k\geq1}
    \frac{Q^k}{
        k\,
        2\sin(k\epsilon_1/2)\,
        2\sin(k\epsilon_2/2)
    },
\]
and hence
\begin{equation}\label{eqFNS}
    F^{\mathrm{NS}}(\epsilon,t)
    =
    -\frac12
    \sum_{k\geq1}
    \frac{Q^k}{
        k^2\sin(k\epsilon/2)
    }.
\end{equation}
This expression fixes the normalization used throughout the paper.
The formal $\check\epsilon=\tfrac{\epsilon}{2\pi}$ expansion and its Borel transform will be
derived in Section~\ref{sec:ingeneralBS}.

\subsection{Borel-Laplace summation}\label{subsec:borel-laplace}

Introduce the resurgence variable
$
    z=\check\epsilon^{-1}.
$
Let
\[
    \widetilde\varphi(z)
    =
    c_0+\sum_{n\geq1}c_nz^{-n}
    \in\mathbb C[[z^{-1}]]
\]
be a Gevrey-$1$ formal power series \cite{MS16}. Its Borel transform is
\[
    \BB\widetilde\varphi
    =
    c_0\delta+\widehat\varphi,
    \qquad
    \widehat\varphi(\zeta)
    =
    \sum_{n\geq1}
    c_n\frac{\zeta^{n-1}}{(n-1)!},
\]
where $\delta$ denotes the Dirac symbol supported at the origin of
the Borel plane. The Gevrey-$1$ condition ensures that the series defining
$\widehat{\varphi}$ has a positive radius of convergence. Hence
$\widehat{\varphi}$ determines a holomorphic germ at $\zeta=0$.
Let
$
    \rho_\theta
    =
    e^{\mathrm{i}\theta}\mathbb R_{>0}.
$
Suppose that $\widehat\varphi$ admits analytic continuation along
$\rho_\theta$ and satisfies an exponential estimate
\[
    \lvert\widehat\varphi(\zeta)\rvert
    \leq
    C e^{A\lvert\zeta\rvert}.
\]
Its Laplace transform along $\rho_\theta$ is
\[
    \LL_\theta\widehat\varphi(z)
    =
    \int_{\rho_\theta}
    e^{-z\zeta}
    \widehat\varphi(\zeta)\,d\zeta.
\]
And the corresponding Borel-Laplace sum is
\[
    \SS_\theta\widetilde\varphi(z)
    =
    \LL_\theta
    \BB\widetilde\varphi(z)
    =
    c_0+
    \int_{\rho_\theta}
    e^{-z\zeta}
    \widehat\varphi(\zeta)\,d\zeta.
\]
It defines a holomorphic function in the half-plane
$
    \operatorname{Re}
    \left(
        ze^{\mathrm{i}\theta}
    \right)>A.
$

If $\rho_\theta$ is a singular direction, one must specify how the
singularities on the ray are circumvented. Let
\[
    \widehat\varphi^{\,\theta^+},
    \qquad
    \widehat\varphi^{\,\theta^-}
\]
denote the determinations obtained by analytic continuation above and
below the singular ray. Provided that they satisfy suitable
exponential estimates, the lateral Borel sums are defined by
\[
    \SS_{\theta^\pm}\widetilde\varphi(z)
    =
    c_0+
    \int_{\rho_\theta}
    e^{-z\zeta}
    \widehat\varphi^{\,\theta^\pm}(\zeta)\,d\zeta.
\]

\subsection{Alien derivatives}
\label{subsec:alien-derivations}

Alien calculus, introduced by Écalle as a fundamental ingredient of
resurgence theory \cite{Ecalle1981}, encodes the singularities
of analytically continued Borel transforms and the corresponding Stokes
phenomena.  We use the extension to general resurgent singularities
reviewed in \cite[Sec.~2.7]{LSS2026}; in particular, we do not assume
that the singularities are simple.

Fix $\omega_1\in\mathbb{C}\setminus\mathbb{R}_{\leq 0}$ and set
$
    \Omega=\mathbb{Z}\omega_1,\,\,
    \Omega^*=\Omega\setminus\{0\}.
$
Following \cite[Sec.~2.7]{LSS2026}, the space of
$\Omega$-continuable singularities at the origin is
\begin{equation}
    \mathring{\mathscr R}_{\Omega}
    :=
    \mathcal O(\mathscr R_{\Omega^*})
    \big/
    \mathcal O(\mathscr R_{\Omega}).
    \label{eq:continuable-singularities}
\end{equation}
The canonical projection is denoted by
\begin{equation}
    \operatorname{sing}_0:
    \mathcal O(\mathscr R_{\Omega^*})
    \longrightarrow
    \mathring{\mathscr R}_{\Omega}.
\end{equation}
So an element
\begin{equation}
    \mathring\varphi
    =
    \operatorname{sing}_0(\check\varphi)
\end{equation}
is represented by a major $\check\varphi$, defined modulo functions
belonging to $\mathcal O(\mathscr R_{\Omega})$.

The minor of $\mathring\varphi$ is the monodromy variation
\begin{equation}
    \operatorname{min}\mathring\varphi(\zeta)
    :=
    \check\varphi(\zeta)
    -
    \check\varphi(e^{-2\pi i}\zeta).
    \label{eq:minor}
\end{equation}
This definition is independent of the choice of the major \cite{MS16}.

Let
\begin{equation}
    \pi:\widetilde{\mathbb C}^{\,*}\longrightarrow\mathbb C^*
\end{equation}
be the Riemann surface of the logarithm and let
\begin{equation}
    \widetilde\Omega^*
    :=
    \pi^{-1}(\Omega^*).
\end{equation}
Write
\begin{equation}
    \widetilde\omega=e^{i\pi N}r\omega_1,
    \qquad
    r\in\mathbb Z_{\geq1},
    \quad
    N\in\mathbb Z.
\end{equation}
For
$\varepsilon=(\varepsilon_1,\ldots,\varepsilon_{r-1})
\in\{+,-\}^{r-1}$, let
$\widetilde\gamma(\varepsilon)$ be the corresponding continuation path
which bypasses the $j$-th intermediate singularity on the side
specified by $\varepsilon_j$.  Set
\begin{equation}
    p(\varepsilon)
    :=
    \#\{j:\varepsilon_j=+\},
    \qquad
    q(\varepsilon)
    :=
    \#\{j:\varepsilon_j=-\}.
\end{equation}
The alien derivative associated with $\widetilde\omega$ is defined by
\begin{equation}
    \Delta_{\widetilde\omega}\mathring\varphi
    :=
    \sum_{\varepsilon\in\{+,-\}^{r-1}}
    \frac{p(\varepsilon)!\,q(\varepsilon)!}{r!}\,
    \operatorname{sing}_0
    \left[
        \left(
            \operatorname{cont}_{\widetilde\gamma(\varepsilon)}
            \operatorname{min}\mathring\varphi
        \right)
        (\widetilde\omega+\zeta)
    \right].
    \label{eq:general-alien-derivation}
\end{equation}
The Écalle weights in \eqref{eq:general-alien-derivation} turn the
path-dependent extraction of singularities into a derivation of the
resurgent algebra.

When a lift of each singular point has been fixed, we suppress the
tilde and write $\Delta_\omega$.  On a resurgent transseries algebra
stable under these operators, the pointed alien derivation is
\begin{equation}\label{eqpointalien}
    \dot\Delta_\omega
    \defeq
    e^{-\omega z}\Delta_\omega.
\end{equation}
The symbolic Stokes automorphism in the direction $\theta$ is then
formally given by
\begin{equation}
    \DDE_\theta^+
    \defeq
    \exp\big(
        \sum_{\substack{\omega\in\Omega^*\\
                        \arg\omega=\theta}}
        \dot\Delta_\omega
    \big).
\end{equation}
Whenever the relevant lateral Borel-Laplace sums exist and the formal Stokes
relation is analytically realizable, our convention is
\begin{equation}\label{eqStokes}
    \mathcal S_{\theta^-}
    =
    \mathcal S_{\theta^+}\circ\DDE_\theta^+.
\end{equation}

\section{Resurgence Analysis of NS Free Energy}
\label{sec:ingeneralBS}

In this section, we mainly employ the methods provided in \cite{AHT2023} and \cite{GK2021}, in conjunction with the alien derivatives, to present the resurgent structure of the topological-string free energy in the NS limit, and also to establish the relationship between the Borel sum and Ref. \cite{AHT2023}.

For any $x\in \C$, the Bernoulli polynomials $\{B_n(x)\}_{n\ge 0}$ are defined by the exponential generating function
\begin{equation}\label{eq:Bernoulli_GF}
\frac{\zeta e^{x\zeta}}{e^\zeta - 1}
=
\sum_{n=0}^{\infty} B_n(x)\,\frac{\zeta^n}{n!},
\qquad |\zeta|<2\pi,
\end{equation}
especially, $B_n(x)=\sum_{l=0}^{n}\binom{n}{l}B_lx^{n-l}$.

\begin{Proposition}
The first four Bernoulli polynomials are given by
\begin{equation*}
\begin{aligned}
B_0(x) &= 1,\\
B_1(x) &= x - \frac{1}{2},\\
B_2(x) &= x^2 - x + \frac{1}{6},\\
B_3(x) &= x^3 - \frac{3}{2}x^2 + \frac{1}{2}x.
\end{aligned}
\end{equation*}
\end{Proposition}

\begin{Remark}
\begin{itemize}
\item The Bernoulli numbers are defined by $B_n := B_n(0)$.
\item The Bernoulli polynomials satisfy the differential relation
\begin{equation}
\frac{d}{dx} B_n(x) = n B_{n-1}(x),
\end{equation}
and the symmetry property
\begin{equation}
B_n(1-x) = (-1)^n B_n(x).
\end{equation}
\end{itemize}
\end{Remark}

\subsection{Resurgence structure}\label{sec3}

The free energy introduced in Section~2 (cf.~\eqref{eqFNS}) gives rise
to the following formal Laurent series in $\check\ve$:
\begin{equation}
\begin{split}
\WFNS(\ve,t+(x-1/2)\check\ve)
    =&-\f{1}{2\pi \check\ve}\Li_3(Q)-i(x-1/2)\Li_2(Q)\\
    &\qquad-\f{1}{2\pi}\sum_{n=2}^\infty \pt_t^n\Li_3(Q)\check{\ve}^{n-1}\f{B_n(x)}{n!}.
\end{split}    
\end{equation}
Since the leading term $-\f{1}{2\pi \check\ve}\Li_3(Q)$ and the constant term $-i(x-\tfrac12)\Li_2(Q)$ do not affect the resurgence of the regular part 
$$
\Phi(\check\ve,t,x):=-\f{1}{2\pi}\sum_{n=2}^\infty \pt_t^n\Li_3(Q)\check{\ve}^{n-1}\f{B_n(x)}{n!},
$$ these two terms are retained in the resurgence analysis while operations are performed exclusively on the regular part.

\begin{thmA}\label{generalresurgence}
For the formal power series $\Phi(\check\ve,t,x)\in \C\{t,x\}[[\check\ve]]$, there exist the following resurgent structures:
\begin{enumerate}
  \item Let $\operatorname{Im}(t)>0$ and $x\in[0,1]$, and consider the
following rays in the $\zeta$-plane:
\[
    \ell_k\defeq
    2\pi i(t+k)\cdot\mathbb{R}_{<0},\, k\in\mathbb{Z},
    \quad
    \ell_\infty
    :=
    i\mathbb{R}_{<0}.
\]
For any ray
$\rho=e^{i\theta}\mathbb{R}_{>0}$ satisfying
$
    \rho\neq\pm\ell_k
$ for all $k\in\mathbb{Z}$,
$
    \rho\neq\pm\ell_\infty,
$
the formal series 
$
\Phi(\check\ve,t,x)
$ is Borel summable
in the direction $\rho$ with Borel transform:
\begin{equation}
    G(\zeta, t, x)=\f{1}{2\pi} \sum_{m\geqslant 1}\Big(\f{e^{2\pi i xm}}{m^2}
     \Li_1(e^{2\pi it+\zeta/m})+\f{e^{-2\pi i xm}}{m^2} \Li_1(e^{2\pi it-\zeta/m})\Big).
\end{equation}
Its Borel sum
\begin{equation}\label{genbs}
\begin{split}
\FNS_\rho(\ve,t+(x-1/2)\check{\ve})
    =-\f{1}{2\pi \check\ve}\Li_3(Q)&-i(x-1/2)\Li_2(Q)\\
    &+\int_\rho d\zeta e^{-\zeta/{\check\ve}}G(\zeta,t,x)
\end{split} 
\end{equation}
is holomorphic 
in \(\check\ve\) on the open half-plane
\[
\mathbb{H}_\rho
=
\left\{
\check\ve\in\mathbb{C}
\;\middle|\;
\operatorname{Re}\left(e^{i\theta}\check\ve^{-1}\right)>0
\right\}.
\]
\item The formal Laurent series $\WFNS(\ve,t+(x-1/2)\check{\ve})$
  is resurgent. The singularities of $G(\zeta,t,x)$ are logarithmic
and occur precisely at
\[
\zeta=\pm 2\pi i m(t+k),
\qquad m\geq 1,\quad k\in\Z.
\]
   Its alien derivatives are given by
  \begin{equation}
    \Delta_{\pm m\cdot 2\pi i(t+k)} \WFNS(\ve,t+(x-1/2)\check{\ve})= -i\f{e^{\mp 2\pi i xm}}{m^2}\check\ve.
  \end{equation}
\item The Stokes automorphism in the direction $\th_\pm\equiv\arg\big(\mp 2\pi i(t+k)\big)\pmod{2\pi}$ is given by
  \begin{equation}\label{stk}
    \FNS_{\pm \rho}(\ve,t+(x-1/2)\check{\ve})-\FNS_{\pm \rho'}(\ve,t+(x-1/2)\check{\ve})=-i\check\ve \Li_2(e^{\pm 2\pi ix\pm 2\pi i(t+k)/\check\ve}),
  \end{equation}
  which is holomorphic on $\H_{\pm\rho}\cap\H_{\pm \rho'}$,
  where \(\pm\rho\) lies immediately to the right of the Stokes direction
\(\theta_\pm\), while \(\pm\rho'\) lies immediately to its left.
\end{enumerate}
\end{thmA}

\begin{Remark}
We do not know the geometric or physical meaning of the parameter $x$ introduced in $\WFNS$.
\end{Remark}

\begin{proof}[\bf The proof of 1.]

The Borel transform of the formal power series
$
\Phi(\check\ve,t,x)
$
with respect to the resurgent variable $\check{\ve}$
is given by
\begin{equation}
    G(\zeta,t,x)=-\f{1}{2\pi}\sum_{n=2}^\infty \pt_t^{n}\Li_3(Q)\f{\zeta^{n-2}}{(n-2)!}\f{B_{n}(x)}{{n}!}.
\end{equation}
It can be written as the Hadamard product of the following two factors
\begin{equation}
\left\{
\begin{aligned}
    f_1(\zeta,x)\defeq&-\f{1}{2\pi}\sum_{n=2}^\infty\f{B_{n}(x)}{n!}\zeta^{n-2},\\
    f_2(\zeta,t)\defeq&\sum_{n=2}^\infty\pt_t^{n}\Li_3(Q)\f{\zeta^{n-2}}{(n-2)!}.
\end{aligned}
\right.
\end{equation}

The generating function of the Bernoulli polynomials $B_n(x)$ has
radius of convergence $r_1=2\pi$ in the variable $\zeta$.
Consequently, we get 
\[
f_1(\zeta,x)=-\f{1}{2\pi}\left(\f{e^{x\zeta}}{\zeta(e^\zeta-1)}-\f{1}{\zeta^2}-\f{x-\f12}{\zeta}\right),\quad |\zeta|<2\pi.
\]
On the other hand, we have
\[
f_2(\zeta,t)=(2\pi i)^2\Li_1(e^{2\pi i(t+\zeta)}),\quad \abs{\zeta}<r_2(t)\defeq\operatorname{dist}(t,\mathbb Z).
\]
Therefore, we obtain
\[
G(\zeta,t,x)=(f_1(\,\cdot\,,x) \circledast f_2(\,\cdot\,,t))(\zeta)
\]
converges for $|\zeta|< r_1 r_2(t)$. 

Thus, for $r\in (0,r_1)$, the Hadamard product yields the following integral
representation:
\begin{equation}
\begin{split}
    G(\zeta,t,x)=&\f{1}{2\pi i}\int _{|s|=r}\f{ds}{s}f_1(s,x)f_2(\zeta/s,t)\\
    =&-i\int_{|s|=r}\f{ds}{s}\Big(\f{e^{xs}}{s(e^s-1)}-\f{1}{s^2}-\f{x-\f12}{s}\Big)
        \Li_1(e^{2\pi i(t+\zeta/s)}).
\end{split}
\end{equation}

We may choose $r$ such that $
\frac{|\zeta|}{r_2(t)} <r<2\pi$
so that $f_2(\zeta/s,t)$ is holomorphic along the contour. Moreover,
its branch points in the $s$-plane are located at
\[
    s_k=\frac{\zeta}{k-t},
    \qquad k\in\mathbb Z,
\]
and satisfy
\[
    |s_k|
    \leq
    \frac{|\zeta|}{r_2(t)}
    <r.
\]
The branch cuts may therefore be chosen inside the contour
$|s|=r$, whereas the nonzero singularities of
$\tfrac{1}{e^s-1}$ lie outside it.

Hence, for $x\in[0,1]$, one may deform the contour to $\infty$, capturing the simple poles of the first factor
(notice that this encircles the poles clock-wise), 
without crossing any branch cut of the second factor:
\begin{equation}
\begin{split}
    G(\zeta, t, x)=&-2\pi \sum_{m\in \Z-\{0\}}\lim_{s\to 2\pi i m}\left(\f{s-2\pi i m}{s^2(e^s-1)}\cdot e^{xs}\right)
     \cdot \Li_1\big(e^{2\pi it+\zeta/m}\big)\\
    =&\f{1}{2\pi} \sum_{m\in \Z-\{0\}}\f{e^{2\pi i xm}}{m^2} \Li_1(e^{2\pi it+\zeta/m})\\
    =&\f{1}{2\pi} \sum_{m\geqslant 1}\left(\f{e^{2\pi i xm}}{m^2} \Li_1(e^{2\pi it+\zeta/m})+\f{e^{-2\pi i xm}}{m^2} \Li_1(e^{2\pi it-\zeta/m})\right).
\end{split}
\end{equation}
Let $S_{\rho,\delta}=\{\zeta\in \C\mid \textrm{dist}(\zeta, \rho)<\delta\}$. We choose $\delta>0$ sufficiently small so that
$S_{\rho,\delta}$ does not intersect any branch point, as illustrated
in Figure~\ref{figdomain}. { As $|\zeta|\to\infty$ along $\rho$,
$
|G(\zeta,t,x)|
\sim
\frac{\bigl|\operatorname{Li}_3(e^{2\pi i x})\bigr|}{2\pi}
|\zeta|.$}
Consequently, for every $B>0$, there exists a constant $A>0$ such that
\begin{equation}
    \left|G(\zeta,t,x)\right|
    \leq
    A e^{B|\zeta|},
    \qquad
    \zeta\in S_{\rho,\delta}.
\end{equation}
\begin{figure}[ht]
\centering
\includegraphics[scale=0.35]{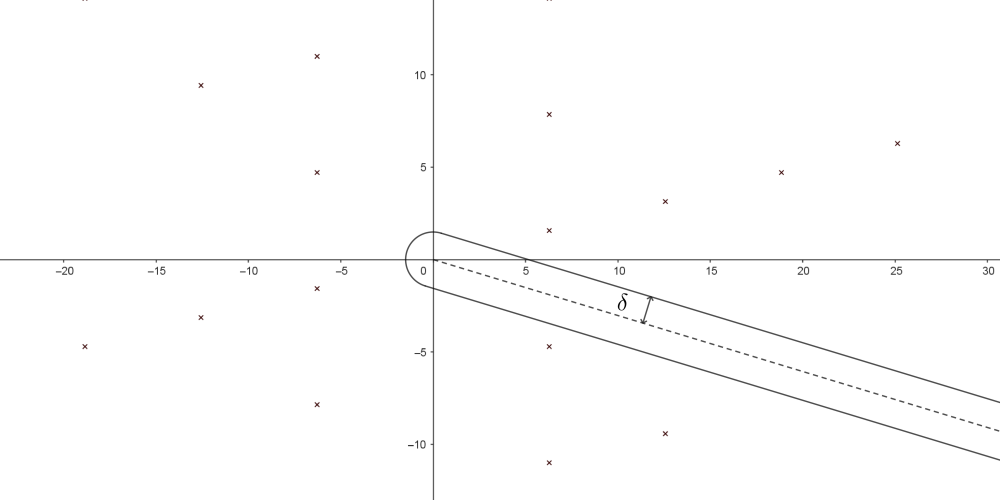}
\caption{A half-strip $S_{\rho,\delta}$ extending in the direction $\rho$.}
\label{figdomain}
\end{figure}
Since the exponential-growth estimate holds for every $B>0$, for
$\operatorname{Im}(t)>0$ and $x\in[0,1]$, the Laurent series $\WFNS(\ve,t+(x-1/2)\check\ve)$
is Borel summable in the direction $\rho$, and its Borel sum 
\begin{equation}
\FNS_\rho(\ve,t+(x-1/2)\check{\ve})
    =-\f{1}{2\pi \check\ve}\Li_3(Q)-i(x-1/2)\Li_2(Q)+\int_\rho d\zeta e^{-\zeta/{\check\ve}}G(\zeta,t,x)   
\end{equation}
is holomorphic in $\mathbb H_\rho$.
\end{proof}

\begin{proof}[\bf The proof of 2.]
For $m>0$ and $k\in\mathbb Z$, the alien derivative of $G(\zeta,t,x)$ at $-m\cdot 2\pi i(t+k)$ is given by
\begin{equation}
\begin{split}
   &\Delta_{-m\cdot 2\pi i(t+k)}G(\zeta,t,x)\\
  =&\Delta_{-m\cdot 2\pi i(t+k)}\left(\f{1}{2\pi}\f{e^{2\pi i xm}}{m^2}\Li_1(e^{2\pi it+\zeta/m})\right)\\
  =&\sing_0\left(\f{1}{2\pi}\f{e^{2\pi i xm}}{m^2}\Li_1(e^{\zeta/m})\right)\\
  =&-i\f{e^{2\pi i xm}}{m^2}.
\end{split}
\end{equation}
Moreover, we find that $\Delta_{\om}\left(\f{1}{2\pi}\f{e^{2\pi i xm}}{m^2}\Li_1(e^{2\pi it+\zeta/m})\right)=0,\quad \om
\notin\{-m\cdot 2\pi i(t+k)\mid k\in \Z\}$.

Equivalently, this relation can be written as
\[
    \Delta_{- m\cdot 2\pi i(t+k)} \WFNS(\ve,t+(x-1/2)\check{\ve})
    = -i\f{e^{2\pi i xm}}{m^2}\check\ve.
\]
Similarly, on the opposite side, we obtain the corresponding alien
derivative
\begin{equation}
\begin{split}
   &\Delta_{m\cdot 2\pi i(t+k)}G(\zeta,t,x)\\
  =&-i\f{e^{-2\pi i xm}}{m^2}.
\end{split}  
\end{equation}
\end{proof}

\begin{proof}[\bf The proof of 3.]
We prove the Stokes structure in the particular direction $\theta=\arg\big(-2\pi i(t+k)\big)\pmod{2\pi}$.

We first compute the pointed alien derivative
\[
    \dot{\Delta}_{- m\cdot 2\pi i(t+k)} \WFNS(\ve,t+(x-1/2)\check{\ve})
    = -ie^{m\cdot 2\pi i(t+k)/\check\ve}\f{e^{2\pi i xm}}{m^2}\check\ve,
\]
from which we determine the symbolic Stokes automorphism
\[
    \DDE_\theta^+ \WFNS(\ve,t+(x-1/2)\check{\ve})=\WFNS(\ve,t+(x-1/2)\check{\ve})-i\check\ve\sum_{m=1}^\infty e^{m\cdot 2\pi i(t+k)/\check\ve}\f{e^{2\pi i xm}}{m^2}.
\]
Finally, applying formula~\eqref{eqStokes}, we obtain the Stokes
discontinuity
\[
    \FNS_{\rho}(\ve,t+(x-1/2)\check{\ve})-\FNS_{\rho'}(\ve,t+(x-1/2)\check{\ve})
    =-i\check\ve \Li_2(e^{2\pi ix+ 2\pi i(t+k)/\check\ve}),
\]
as an identity of holomorphic functions on $\H_{\rho}\cap\H_{\rho'}$, where $\rho$
lies immediately to the right of the direction $\theta$, while $\rho'$ lies
immediately to its left.
\end{proof}

\begin{Proposition}\label{Prolimits}
Let $x\in [0,1]$ and $\rho_k$ be a ray between $\ell_k$ and $\ell_{k-1}$. Assume that 
$0<\operatorname{Re}(t)<1$, $\operatorname{Im}(t)>0$ and set $P=e^{2\pi it/\check\ve}$. Then
$$
\begin{array}{c|c|c}
\substack{\text{Limiting}\\ \text{ray}}&
\text{Region of }\check\ve&
\text{Lateral limit}\\ \hline
\ell_\infty^- &\operatorname{Re}(\check\ve)>0\operatorname{Im}(\check\ve)<0&\lim\limits_{k\to +\infty}\FNS_{\rho_k}(\ve,t+(x-1/2)\check{\ve})\\
\ell_\infty^+ &\operatorname{Re}(\check\ve)<0\operatorname{Im}(\check\ve)<0,|P^{-1}|<1&\lim\limits_{k\to -\infty}\FNS_{-\rho_k}(\ve,t+(x-1/2)\check{\ve})\\
-\ell_\infty^+
&\operatorname{Re}(\check\ve)<0\operatorname{Im}(\check\ve)>0&\lim\limits_{k\to +\infty}\FNS_{-\rho_k}(\ve,t+(x-1/2)\check{\ve})\\
-\ell_\infty^-
&\operatorname{Re}(\check\ve)>0\operatorname{Im}(\check\ve)>0,|P|<1&\lim\limits_{k\to -\infty}\FNS_{\rho_k}(\ve,t+(x-1/2)\check{\ve})
\end{array}
$$
in each of the following cases, the indicated lateral limit, where $\ell_\infty^+$ denotes approaching $\ell_\infty$ from the left and $\ell_\infty^-$ denotes approaching $\ell_\infty$ from the right, 
exists and is equal to $\FNS(\ve,t+(x-1/2)\check{\ve})$. 
\end{Proposition}

To complete the proof of Proposition \ref{Prolimits}, 
we need the following lemma. 

For $x\in [0,1]$, the following integral representation is given in \cite{AHT2023,Narukawa2004}:
\begin{equation}\label{eq11}
\FNS_{\text{np}}(\ve, t+(x-1/2)\check\ve) = 2\pi \int_{\mathbb{R} + i0^+}
\frac{e^{(t +x\check\ve )s}}{(e^s - 1)(e^{\check\ve s} - 1)} \frac{\mathrm{d}s}{s^2},
\end{equation}
which is valid for $\operatorname{Re}(\check\ve)>0$, and 
$-x\operatorname{Re}(\check\ve)<\operatorname{Re} (t)<(1-x)\operatorname{Re}(\check\ve)+1$.

\begin{Lemma}\label{Lem2}
Let $0<\operatorname{Re} (t)<1$ with $\operatorname{Im} t>0$, and let $x\in(0,1)$ and $\check\ve>0$. Then
\begin{equation}\label{intp}
\FNS_{\R>0}(\ve,t+(x-1/2)\check\ve)=-\f{1}{2\pi}\int_{\R}dv\f{1}{1+e^{v-2\pi i(x-1/2)}}\Li_2(e^{\check{\epsilon} v + 2\pi i t}).
\end{equation}
\end{Lemma}
\begin{proof}
Consider
\begin{equation}
\FNS_{\R>0}(\epsilon,t+(x-1/2)\check\ve)=
-\frac{1}{2\pi}
\int_{\R}
\frac{\Li_2(e^{\check\ve v+2\pi it})}{1+e^{v-2\pi i(x-1/2)}}\,dv.
\end{equation}
Using
$
\frac{d}{dv}\log(1+e^{-v+2\pi i(x-1/2)})
=
-\frac{1}{1+e^{v-2\pi i(x-1/2)}},
$
we obtain
\[
\frac{1}{1+e^{v-2\pi i(x-1/2)}}
=
-\frac{d}{dv}\log(1+e^{-v+2\pi i(x-1/2)}).
\]
Hence
\begin{equation}
F^{NS}_{\R>0}(\ve,t+(x-1/2)\check\ve)
=
\frac{1}{2\pi}
\int_{\R}
\Li_2(e^{\check\ve v+2\pi i t})
\,d\log(1+e^{-v+2\pi i(x-1/2)}).
\end{equation}
Using integration by parts and the fact that the boundary terms
vanish, we obtain the following integral representation
\begin{equation}
F^{NS}_{\R>0}(\ve,t+(x-1/2)\check\ve)
=
-\frac{1}{2\pi}
\int_{\mathbb R}
\log(1+e^{-v+2\pi i(x-1/2)})
\,
\frac{d}{dv}
\Li_2(e^{\check\epsilon v+2\pi i t})
\,dv.
\end{equation}
Furthermore, we have formula
\begin{equation}
F^{NS}_{\R>0}(\ve,t+(x-1/2)\check\ve)
=
-\frac{\check\ve}{2\pi}
\int_{\mathbb R}
\log(1+e^{-v+2\pi i(x-1/2)})
\Li_1(e^{\check\ve v+2\pi it})
\,dv.
\end{equation}
Splitting the contour into positive and negative half-lines and making
the change of variables $v\mapsto -v$ on the negative half-line yields
\begin{equation}\label{eqr0}
\begin{split}
 &\FNS_{\R>0}(\ve,t+(x-1/2)\check\ve)\\
=&-\frac{\check\ve}{2\pi}
\int_0^\infty
\log(1+e^{-v+2\pi i(x-1/2)})
\Li_1(e^{\check\ve v+2\pi it})\,dv\\
&\quad-\frac{\check\ve}{2\pi}
\int_0^\infty
\log(1+e^{-v-2\pi i(x-1/2)})
\Li_1(e^{-\check\ve v+2\pi i t})\,dv\\
&\qquad-\frac{\check\ve}{2\pi}\int_{0}^{+\infty}
\big(v+2\pi i (x-1/2)\big)\Li_1(e^{-\check\ve v+2\pi it})\,dv.
\end{split}
\end{equation}
Next, using the expansion
$$
\log(1+e^{-v+2\pi i(x-1/2)})
=
\sum_{m=1}^{\infty}
\frac{(-1)^{m-1}}{m}e^{-m(v-2\pi i(x-1/2))},
$$
the first integral in \eqref{eqr0} is given by
\begin{equation}
-\frac{\check\ve}{2\pi}
\int_0^\infty\sum_{m=1}^{\infty}
\frac{(-1)^{m-1}}{m}
e^{-m(v-2\pi i(x-1/2))}
\Li_1(e^{\check\ve v+2\pi it})
\,dv.
\end{equation}
Setting $\zeta=m\check\epsilon v$, we further obtain
\begin{equation}
\frac{1}{2\pi}
\int_0^\infty e^{-\zeta/\check\ve}\sum_{m=1}^{\infty}
\frac{e^{2\pi i m x}}{m^2}
\Li_1(e^{2\pi it+\zeta/m})\,d\zeta.
\end{equation}
The second integral in \eqref{eqr0} can be evaluated in the same way,
yielding
\begin{equation}
\frac{1}{2\pi}
\int_0^\infty e^{-\zeta/\check\ve}\sum_{m=1}^{\infty}
\frac{e^{-2\pi i m x}}{m^2}
\Li_1(e^{2\pi it-\zeta/m})\,d\zeta.
\end{equation}
Applying the same procedure to the third term in \eqref{eqr0}, we
obtain
\[
   -\f{1}{2\pi \check\ve}\Li_3(Q)-i(x-1/2)\Li_2(Q).
\]
Combining the above results, we get formula~\eqref{intp}.
\end{proof}

{
\begin{Remark}
The endpoints $x=0$ and $x=1$ are discussed in Appendix~A of \cite{AHT2023}; we refer to Section~\ref{seclimit} to highlight the relationship between our results and theirs.
\end{Remark}}
\begin{Lemma}
Let $x\in(0,1)$ and $\check{\ve}>0$. Let $t\in\mathbb C$ satisfy
$\operatorname{Im}(t)>0$ and $ 0< \operatorname{Re}(t) <1$. Then the following identity holds:
\begin{equation}\label{eq3}
\FNS_{\text{np}}(\ve, t+(x-1/2)\check\ve)=\FNS_{\R>0}(\ve,t+(x-1/2)\check\ve).
\end{equation}
\end{Lemma}

\begin{proof}
  Provided that the assumptions of Lemma~\ref{Lem2} are satisfied,
we have the following integral representation:
\begin{equation}\label{eq22}
\FNS_{\R>0}(\ve,t+(x-1/2)\check\ve)=-\f{1}{2\pi}\int_{\R}dv\f{1}{1+e^{v-2\pi i(x-1/2)}}\Li_2(e^{\check{\epsilon} v + 2\pi i t}).
\end{equation}
In what follows, we employ the Fourier-analytic method developed in \cite[Section~2.4]{GK2021}  and subsequently applied in
\cite[Proposition~A.5]{AHT2023}. For sufficiently small $\delta>0$,  we define the auxiliary
functions $f_{\delta}(v)$ and $g_\delta(v,x)$, incorporating the parameter
$x$ into the former:
\begin{align}
f_{\delta}(v) &\defeq e^{-\delta v} \text{Li}_2\left(e^{\check{\epsilon}v + 2\pi i t}\right), \\
g_{\delta,x} (v)&\defeq -\frac{1}{2\pi} \frac{e^{\delta v}}{1+e^{v+2\pi i(x-1/2)}}.
\end{align}
Under the assumptions of the lemma, these functions belong to $L^2(\mathbb R)$.

By Plancherel's theorem, 
the inner product is preserved under the Fourier transform $\mathcal{F}$:
\begin{equation}
\langle f_\delta,g_{\delta,x}\rangle
=
\langle
\mathcal Ff_{\delta},
\mathcal Fg_{\delta,x}
\rangle
= \int_{\mathbb{R}} (\mathcal{F}f_\delta)(v) \overline{(\mathcal{F}g_{\delta,x})(v)} {d}v
\end{equation}
where the Fourier transform operator is defined by:
$(\mathcal{F}h)(\xi) = \int_{\mathbb{R}} h(v) e^{2\pi i \xi v} \mathrm{d}v$.
The Fourier transforms of $f_{\delta}$ and $g_{\delta,x}$ follow from integration by parts and the residue theorem. 
Substituting these into Plancherel’s identity and letting $\delta\to0^+$ yields the equality of \eqref{eq22} and \eqref{eq11}. The computation is left to the reader.
\end{proof}

Next, we give the proof of Proposition \ref{Prolimits}.
\begin{proof}
To begin with, the residue formula allows us to compute integral \eqref{eq11}. 
The calculation in the upper half-plane yields 
\begin{equation}\label{res}
  \FNS_{\text{np}}(\ve, t+(x-1/2)\check\ve)
  =i\check\ve\sum_{k=1}^{\infty}\f{P^ke^{2\pi ixk}}{k^2(1-p^k)}
  +\FNS(\ve,t+(x-1/2)\check\ve)  
\end{equation}
where $P=e^{2\pi it/\check\ve},\,\,\,p=e^{2\pi i/\check\ve}$.
We only give the limit as the integration contour tends to the ray $\ell^-_\infty$, while the other three cases follow from the symmetry of the Borel Sum of series $\WFNS(\ve,t+(x-1/2)\check\ve)$.

For $\check\ve$ satisfying condition  $\operatorname{Re}(\check\ve)>0,\,\, \operatorname{Im}(\check\ve)<0$, we have
 $|p|<1$,$|P|<1$. The Stokes jump formula gives
 \begin{equation}
    \FNS_{\rho_k}(\ve,t+(x-1/2)\check{\ve})
    -\FNS_{\rho_{k+1}}(\ve,t+(x-1/2)\check{\ve})=i\check\ve \Li_2(e^{2\pi ix+ 2\pi i(t+k)/\check\ve}).
  \end{equation}
Hence, for $N\geqslant 1$,
\begin{equation}\label{eq4}
\begin{split}
\FNS_{\rho_0}(\ve,t+(x-1/2)\check{\ve})
-\FNS_{\rho_{N+1}}(\ve,t+&(x-1/2)\check{\ve})=\\
&i\check\ve\sum_{k=0}^{N} \Li_2(e^{2\pi ix+ 2\pi i(t+k)/\check\ve}).
\end{split}
\end{equation}
Moreover, $\left|\sum\limits_{k=0}^{\infty} \Li_2(e^{2\pi ix}Pp^k)\right|\leqslant\sum\limits_{n=1}^{\infty} \f{|P|^n}{n^2(1-|p|^n)}<\infty$.
The existence of the limit is established; therefore, by absolute convergence, we obtain
\[
\sum\limits_{k=0}^{\infty} \Li_2(e^{2\pi ix}Pp^k)
=\sum_{n=1}^{\infty} \f{e^{2\pi i xn}P^n}{n^2(1-p^n)}
\]

Since $\rho_0$ may be chosen as $\R_{> 0}$, we have 
\begin{equation}\label{eq5}
\FNS_{\rho_0}(\ve,t+(x-1/2)\check\ve)=
\FNS_{\R_{>0}}(\ve,t+(x-1/2)\check\ve).
\end{equation}
For $x \in (0,1)$, combining (\ref{eq3}), (\ref{res}), (\ref{eq4}), and (\ref{eq5}), we obtain
\[
\begin{aligned}
    \lim_{N\to+\infty}\FNS_{\rho_N}(\ve,t+(x-1/2)\check\ve)
    &=
    \FNS_{\mathrm{np}}(\ve,t+(x-1/2)\check\ve)
    -
    i\check\ve
    \sum_{n=1}^{\infty}
    \f{e^{2\pi i xn}P^n}{n^2(1-p^n)} \\
    &=\FNS(\ve,t+(x-1/2)\check\ve).
\end{aligned}
\]
For $x$ at the endpoints $0$ and $1$, we refer to the proof given in \cite{AHT2023}.
\end{proof}

\subsection{Difference equation}

When $x=1/2$, $\FNS(\ve,t)$, $\WFNS(\ve,t)$, $\FNS_{np}(\ve,t)$ and $\FNS_{\R>0}(\ve,t)$ satisfy the difference equation
\begin{equation}
  \FNS(\ve,t+\check\ve/2)-\FNS(\ve,t-\check\ve/2)=-i\Li_2(Q).
\end{equation}
Indeed, it is straightforward to verify that $\FNS(\ve,t)$, $\WFNS(\ve,t),$ and $\FNS_{np}(\ve,t)$ satisfy the difference equation using their explicit expressions. As for $\FNS_{\R>0}(\ve,t)$, we can show that it also satisfies the difference equation in two ways. The approach is based on formula \eqref{genbs}, from which 
\[\FNS_{\R>0}(\ve,t+\check{\ve}/2)
    =-\f{1}{\ve}\Li_3(Q)-i\f{\Li_2(Q)}{2}
    +\int_{\R>0} d\zeta e^{-\zeta/{\check\ve}}G(\zeta,t,1)\] and 
\[
\FNS_{\R>0}(\ve,t-\check{\ve}/2)
    =-\f{1}{\ve}\Li_3(Q)+i\f{\Li_2(Q)}{2}
    +\int_{\R>0} d\zeta e^{-\zeta/{\check\ve}}G(\zeta,t,0)
\] 
can be obtained respectively, with $G(\zeta,t,1)=G(\zeta,t,0)$ and subtracting the two equations yields the result.

\subsection{Limits of the parameter $x$ to the endpoints $0^+$ and $1^-$}\label{seclimit}

In this section, we establish the relation between $\FNS_{\R>0}(\ve,t+(x-1/2)\check\ve)$ when $x \to 0^+$ and $x\to 1^-$ and $W_{\R>0}(\ve,t)$ as given in \cite{AHT2023}.

\begin{Proposition}The following limits holds between the Borel Sum of \(F^{NS}(\ve,t+(x-\f12)\check\ve)\) and \(W(\ve,t)\) from \cite{AHT2023}:
\begin{align}
  \lim_{x\to 0^+} F_{\R>0}^{NS}(\ve,t+(x-\f12)\check\ve)&=W_{\R>0}(\ve,t) +i\Li_2(Q)\label{lim0plus},\\
  \lim_{x\to 1^-} F_{\R>0}^{NS}(\ve,t+(x-\f12)\check\ve)&=W_{\R>0}(\ve,t). 
\end{align}
\end{Proposition}

\begin{proof}
By definition,
\begin{equation}
W_{\mathbb R_{>0}}(\ve,t)
=
-\frac{1}{2\pi}
\int_{\mathbb R+i0^+} 
\frac{
\operatorname{Li}_2
\left(
e^{\check{\ve}u+2\pi i t}
\right)}
{1-e^{u}}
\,du.
\end{equation}
On the other hand, by utilizing \eqref{intp}, making the change of variables $u=v-2\pi ix$ gives
\begin{align}
\FNS_{\R>0}
\left(\ve,t+(x-\frac12)\check{\ve}\right)
&=
-\frac{1}{2\pi}
\int_{\mathbb R}
\frac{
\operatorname{Li}_2
\left(
e^{\check{\ve}v+2\pi i t}
\right)}
{1-e^{v-2\pi i x}}\,dv\\
&=
-\frac{1}{2\pi}
\int_{\mathbb R-2\pi ix}
\frac{
\operatorname{Li}_2
\left(
e^{\check{\ve}(u+2\pi i x)+2\pi i t}
\right)}
{1-e^{u}}
\,du.\label{transform2}
\end{align}
Furthermore, we can evaluate its limits as $x \to 0^+$, which is given by the following expressions:
\begin{align}
\lim_{x\to 0^+}
-\frac{1}{2\pi}
\int_{\mathbb R-2\pi ix}
\frac{
\operatorname{Li}_2
\left(
e^{\check{\ve}(u+2\pi i x)+2\pi i t}
\right)}
{1-e^{u}}
\,du
=-\frac{1}{2\pi}
\int_{\mathbb R- i0^+}
\frac{
\operatorname{Li}_2
\left(
e^{\check{\ve}u+2\pi i t}
\right)}
{1-e^{u}}
\,du
\end{align}
Using Cauchy's theorem, we can obtain the difference between the following two integrals:
\begin{align}
&-\frac{1}{2\pi}
\int_{\mathbb R+i0^+} 
\frac{
\operatorname{Li}_2
\left(
e^{\check{\ve}u+2\pi i t}
\right)}
{1-e^{u}}
\,du-\left(
-\frac{1}{2\pi}
\int_{\mathbb R- i0^+}
\frac{
\operatorname{Li}_2
\left(
e^{\check{\ve}u+2\pi i t}
\right)}
{1-e^{u}}
\,du\right)\\
=&-\frac{1}{2\pi}\cdot 2\pi i\Li_2(e^{2\pi i t})=-i\Li_2(Q).
\end{align}
Consequently, we arrive at \eqref{lim0plus}.

For $x\to 1^-$, we set $\delta=1-x$, making a further change of variables $u=v+2\pi i\delta$,
\begin{align}
\FNS_{\R>0}
\left(\ve,t+(x-\frac12)\check{\ve}\right)
&=
-\frac{1}{2\pi}
\int_{\mathbb R}
\frac{
\operatorname{Li}_2
\left(
e^{\check{\ve}v+2\pi i t}
\right)}
{1-e^{v+2\pi i \delta}}\,dv\\
&=
-\frac{1}{2\pi}
\int_{\mathbb R+2\pi i\delta}
\frac{
\operatorname{Li}_2
\left(
e^{\check{\ve}(u-2\pi i \delta)+2\pi i t}
\right)}
{1-e^{u}}
\,du.
\end{align}
Subsequently, letting $\delta \to 0^+$, it coincides with $W_{\mathbb R_{>0}}(\ve,t)$.
\end{proof}

\section{Refined Gromov-Witten Theory of Local Football}

The geometry used in this section is the local football of
\cite[Sec.~6.1]{YuZong}. For integers $a,b\geq1$, let
\begin{equation}
 \mathbb P^1_{a,b}
 :=\sqrt[a]{(\mathbb P^1,0)}
   \mathop{\times}_{\mathbb P^1}
   \sqrt[b]{(\mathbb P^1,\infty)}
\end{equation}
be the root-stack football, and let $p_0,p_\infty$ be its stacky
points with isotropy groups $\mathbb Z_a$ and $\mathbb Z_b$,
respectively \cite{CadmanRootStacks}. The associated toric
Calabi--Yau three-orbifold is
\begin{equation}
 X_{a,b}
 :=\operatorname{Tot}_{\mathbb P^1_{a,b}}
 \left(\mathcal O_{\mathbb P^1_{a,b}}(-p_0)\oplus
       \mathcal O_{\mathbb P^1_{a,b}}(-p_\infty)\right).
 \label{eq:local-football-geometry}
\end{equation}
It is an orbifold generalization of the resolved conifold $X$, and
$X_{1,1}=X$ \cite[Secs.~6.1 and 6.3]{YuZong}.

Following the refined fivefold construction of
\cite{BriniSchuler,YuZong}, set $\mathcal Z_{a,b}:=X_{a,b}\times
\mathbb C^2$. Let
\begin{equation}
 \boldsymbol\alpha=(1^{k_1},\ldots,(a-1)^{k_{a-1}}),
 \qquad
 \boldsymbol\beta=(1^{l_1},\ldots,(b-1)^{l_{b-1}})
\end{equation}
encode the positive labels of the marked sectors. More precisely, the
evaluation maps at the $p_0$-marked points land in $Z_{\alpha_i}$,
whereas those at $p_\infty$ land in $Z_{-\beta_j}$, and the sign is
the convention of \cite[Sec.~6.1]{YuZong} for the two ends of the
football. These are twisted-sector conditions in orbifold
Gromov--Witten theory \cite{AbramovichGraberVistoli}. Yu and the fourth author defined the refined
invariant by virtual localization,
\begin{equation}
 N^{\epsilon_1,\epsilon_2}_{g,d,\boldsymbol\alpha,\boldsymbol\beta}
 :=\int_{
 [\overline{\mathcal M}_{g,\boldsymbol\alpha,\boldsymbol\beta}
 (\mathcal Z_{a,b},d)^{\mathbb C^*}]^{\mathrm{vir}}}
 \frac{1}{e_{\mathbb C^*}(N^{\mathrm{vir}})},
 \label{eq:refined-local-football-invariant}
\end{equation}
where the one-dimensional torus and its weights are those fixed in
\cite[Sec.~6.1]{YuZong}. The connected generating function and the
partition function are
\begin{align}
 \mathcal F^{\mathrm{ref}}_{a,b}
 &:={}
 \sum_{d\geq1}\sum_{g\geq0}
 \sum_{\substack{k_1,\ldots,k_{a-1}\geq0\\
                 l_1,\ldots,l_{b-1}\geq0}}
 N^{\ve_1,\ve_2}_{g,d,\boldsymbol\alpha,\boldsymbol\beta}
 Q^d
 \prod_{i=1}^{a-1}\frac{x_i^{k_i}}{k_i!}
 \prod_{j=1}^{b-1}\frac{y_j^{l_j}}{l_j!},
 \label{eq:local-football-generating-function}\\
 Z_{a,b}(\ve_1,\ve_2,Q,x,y)
 &:=\exp\bigl(\mathcal F^{\mathrm{ref}}_{a,b}\bigr).
 \label{eq:local-football-partition-definition}
\end{align}
Thus $Q$ records the curve degree, while $x_i$ and $y_j$ couple to
the nontrivial twisted sectors at the two stacky points
\cite[Sec.~6.1]{YuZong}.

\subsection{Partition function}

To avoid a conflict with the K\"ahler coordinate $t$, introduce the
multiplicative vertex weights
\begin{equation}
 \mathfrak t=e^{-\ve_1u},
 \qquad
 \mathfrak q=e^{\ve_2u}.
\end{equation}
For $m=a$ and $b$, set
$\xi_m=e^{2\pi\mathrm{i}/m}$ and
$\omega_m=e^{\pi\mathrm{i}/m}$. The orbifold change of variables is
\begin{align}
 \mathfrak q_k
 &=\xi_a^{-1}\exp\left[-\sum_{r=1}^{a-1}
 \frac{\omega_a^{-2rk}}{a}(\omega_a^r-\omega_a^{-r})x_r\right],
 &&1\leq k\leq a-1,\\
 \mathfrak s_l
 &=\xi_b^{-1}\exp\left[-\sum_{r=1}^{b-1}
 \frac{\omega_b^{-2rl}}{b}(\omega_b^r-\omega_b^{-r})y_r\right],
 &&1\leq l\leq b-1,
\end{align}
as in \cite[Secs.~5.2 and 6.1]{YuZong}. Define
\begin{equation}
 \widehat{\mathfrak q}_k=
 \begin{cases}
  \mathfrak q_k\cdots\mathfrak q_{a-1},&1\leq k\leq a-1,\\
  1,&k=a,
 \end{cases}
 \qquad
 \widehat{\mathfrak s}_l=
 \begin{cases}
  \mathfrak s_l\cdots\mathfrak s_{b-1},&1\leq l\leq b-1,\\
  1,&l=b,
 \end{cases}
\end{equation}
and, for brevity, set
\begin{equation}
 W_{k,l}\defeq
 \widehat{\mathfrak q}_k\widehat{\mathfrak s}_l
 \prod_{j=1}^{a-1}\mathfrak q_j^{-j/a}
 \prod_{j=1}^{b-1}\mathfrak s_j^{-j/b}.
 \label{eq:Wkl-definition}
\end{equation}
Here $W_{k,l}$ is only an abbreviation for the monomial in the gluing
formula, not an additional enumerative invariant. Fractional powers
are taken using the displayed exponential parametrization.

Under the framing conditions of \cite[Sec.~6.2]{YuZong}, the refined
local-football partition function is
\begin{equation}
 Z_{a,b}(\ve_1,\ve_2,Q,x,y)
 =\prod_{r_1,r_2\geq0}
  \prod_{\substack{1\leq k\leq a\\1\leq l\leq b}}
 \left(1-Q\,\mathfrak t^{r_1+\frac12}
             \mathfrak q^{r_2+\frac12}W_{k,l}\right).
 \label{eq:local-football-product}
\end{equation}
Empty products are understood to equal one. The product and the
following logarithmic expansion are interpreted as formal power
series in $Q$ (or first in a domain where the products converge).

Let $Q=e^{2\pi\mathrm{i}t}$. After setting $u=-\mathrm{i}$ so that
$\mathfrak t=e^{\mathrm{i}\ve_1}$ and
$\mathfrak q=e^{-\mathrm{i}\ve_2}$, taking the logarithm of
\eqref{eq:local-football-product} gives
\begin{equation}
\begin{split}
 \log Z_{a,b}
 &=-\sum_{\substack{1\leq k\leq a\\1\leq l\leq b}}
   \sum_{n\geq1}
   \frac{(QW_{k,l})^n}{
   n\,2\sin(n\ve_1/2)\,2\sin(n\ve_2/2)}\\
 &=\sum_{\substack{1\leq k\leq a\\1\leq l\leq b}}
 F^{\mathrm{ref}}
 \left(\ve_1,\ve_2,
 t+\frac{\log W_{k,l}}{2\pi\mathrm{i}}\right).
 \label{eq:local-football-shifted-conifolds}
\end{split}
\end{equation}
This is a direct logarithmic rewriting of the product formula in
\cite[Secs.~6.2 and 6.3]{YuZong}. Although a branch of
$\log W_{k,l}$ is used to display the shifted K\"ahler coordinate,
the series depends only on
$e^{2\pi\mathrm{i}(t+\log W_{k,l}/(2\pi\mathrm{i}))}=QW_{k,l}$.
Consequently,
\begin{equation}\label{eqn:football-conifold}
 Z_{a,b}
 =\exp\left[
 \sum_{\substack{1\leq k\leq a\\1\leq l\leq b}}
 F^{\mathrm{ref}}
 \left(\ve_1,\ve_2,
 t+\frac{\log W_{k,l}}{2\pi\mathrm{i}}\right)\right].
\end{equation}

\subsection{Resurgence Structure}

Equation \eqref{eqn:football-conifold} reduces the study of the refined partition function of the local football to the study of the shifted refined generating function $ F^{\mathrm{ref}} \left(\ve_1,\ve_2,
 t+\frac{\log W_{k,l}}{2\pi\mathrm{i}}\right)$ of the resolved conifold. So we give the following definition.
 
\begin{Definition}
  We define the NS limit  $ \FNS\left(\ve,t+\f{\log W_{k,l}}{2\pi i}\right)$ of $\FREF(\ve_1,\ve_2,t+\frac{\log W_{k,l}}{2\pi i})$ as
\begin{equation}
\begin{split}
  \FNS\left(\ve,t+\f{\log W_{k,l}}{2\pi i}\right)&=\lim_{\ve_2\to 0}\ve_2\FREF(\ve_1,\ve_2,t+\frac{\log W_{k,l}}{2\pi i})|_{\ve_1=\ve}\\
  &=-\sum_{n=1}^{\infty}\f{Q^nW_{k,l}^n}{n^2(2\sin(n\ve/2))}.
\end{split}
\end{equation}  
\end{Definition}
Recall that in Section~\ref{sec3},
$\WFNS\left(\ve,t+\f{\log W_{k,l}}{2\pi i}\right)$
contains only nonzero curve degrees. It is
given by
\begin{equation*}\label{football}
   \WFNS\left(\ve,t+\f{\log W_{k,l}}{2\pi i}\right)=
   -\f{1}{2\pi \check\ve}\Li_3(QW_{k,l})-\f{1}{2\pi}\sum_{n=2}^\infty \pt_t^n\Li_3(QW_{k,l})\check{\ve}^{n-1}\f{B_n(\tfrac12)}{n!}.
\end{equation*}

\begin{thmB}
For the formal Laurent series $\WFNS\left(\ve,t+\f{\log W_{k,l}}{2\pi i}\right)\in \check\ve^{-1}\C\{t,x,y\}[[\check\ve]]$, there exist the following resurgence structures:
\begin{enumerate}
  \item Let $\operatorname{Im}\left(t+\f{\log W_{k,l}}{2\pi i}\right)>0$. Let $\ell_r\defeq\R_{<0}\cdot \big(2\pi i(t+r)+\log W_{k,l}\big)$ for $r\in \Z$ and $\ell_\infty\defeq i\R_{<0}$.
  Then for any ray $\rho $ from $0$ to $\infty$ along the direction distinct from every ray in $\{\pm \ell_r\}_{r\in \Z}\cup \{\pm \ell_\infty\} $, the formal Laurent series $\WFNS\left(\ve,t+\f{\log W_{k,l}}{2\pi i}\right)$ is Borel summable with Borel sum:
\begin{equation}
  \FNS_\rho(\ve, t+\f{\log W_{k,l}}{2\pi i})=-\f{1}{2\pi \check\ve}\Li_3(Q\cdot W_{k,l})+\int_\rho d\zeta e^{-\zeta/\check\ve}G(\zeta,t+\f{\log W_{k,l}}{2\pi i})
\end{equation}
for $\check\ve \in\H_\rho$ where
\[
G\big(\zeta, t+\f{\log W_{k,l}}{2\pi i}\big)=
\f{1}{4\pi} \sum_{m\in \Z-\{0\}}\f{(-1)^m}{m^2}\big(\Li_1(Q W_{k,l}e^{\zeta/m})+\Li_1(Q W_{k,l}e^{-\zeta/m})\big).
\]
\item The formal Laurent series $\WFNS\left(\ve,t+\f{\log W_{k,l}}{2\pi i}\right)$
  is resurgent. The singularities of $G(\zeta,t+\f{\log W_{k,l}}{2\pi i})$ are logarithmic
and occur precisely at
\[
\zeta=\pm m\cdot (2\pi i(t+r)+\log W_{k,l}),
\qquad m\geq 1,\quad r\in\Z.
\]
   and its alien derivatives are given by
  \begin{equation}
  \Delta_{\pm m\cdot (2\pi i(t+r)+\log W_{k,l})}
  \WFNS\left(\ve,t+\f{\log W_{k,l}}{2\pi i}\right)
   =-i\f{(-1)^m}{m^2}\check\ve.
  \end{equation}
  \item The Stokes structure in the direction $\th_\pm\equiv\arg\big(\mp (2\pi i(t+r)+\log W_{k,l})\big)\pmod{2\pi}$ is given by
  \begin{equation}
  \begin{split}
    \FNS_{\pm \rho}(\ve,t+\f{\log W_{k,l}}{2\pi i})-\FNS_{\pm \rho'}(\ve,&t+\f{\log W_{k,l}}{2\pi i})\\
    &=-i\check\ve \Li_2(-e^{\pm \big(2\pi i(t+r)+\log W_{k,l}\big)\big/\check\ve}),
    \end{split}
  \end{equation}
  which is holomorphic on $\H_{\pm\rho}\cap\H_{\pm \rho'}$.
\end{enumerate}
\end{thmB}

\begin{proof}
The resurgence structure of $\WFNS(\ve,t+(x-1/2)\check\ve)$ for $x \in [0,1]$ is given in Theorem \ref{generalresurgence}. Meanwhile, taking $x = 1/2$, we obtain 
\begin{equation}
\WFNS(\ve,t)
    =-\f{1}{2\pi \check\ve}\Li_3(Q)-\f{1}{2\pi}\sum_{n=2}^\infty \pt_t^n\Li_3(Q)\check{\ve}^{n-1}\f{B_n(\tfrac12)}{n!}.  
\end{equation}
The above formulas and \eqref{football} show that the contribution of the shift transformation $t \mapsto t + \tfrac{\log W_{k,l}}{2\pi i}
$ appears in the coefficients of the divergent series. Thus, under the assumptions of the theorem, this is identical to the resurgence structure at $x = 1/2$, which completes the proof of the theorem.
\end{proof}

\begin{Corollary}
  Let $\WFNS(\ve,Q,x,y)=\sum_{\substack{1\leqslant k\leqslant a\\1\leqslant l\leqslant b}}\WFNS(\ve,t+\f{\log W_{k,l}}{2\pi i})$. 
  For different $k$ and $l$, one can choose $W_{k,l}$ sufficiently close to $1$ such that the Stokes directions corresponding to the distinct free energies nearly coincide with direction $\th_\pm\equiv\arg\big(\mp 2\pi i(t+r)\big)\pmod{2\pi}$. Then  the Stokes structure of the total free energy,
{
   as the resummation direction crosses the cluster of rays near
$\theta_\pm$, 
}is given by
  \begin{equation}
    \FNS_{\pm \rho}(\ve,Q,x,y)-\FNS_{\pm \rho'}(\ve,Q,x,y)=-i\check\ve\sum_{\substack{1\leqslant k\leqslant a\\1\leqslant l\leqslant b}} \Li_2(-e^{\pm \big(2\pi i(t+r)+\log W_{k,l}\big)\big/\check\ve}),
  \end{equation}
which is holomorphic on $\H_{\pm\rho}\cap\H_{\pm \rho'}$.
\end{Corollary}

\begin{Remark}
Here, $W_{k,l}$ is sufficiently close to 1, though this condition is not strictly necessary; however, without it, a unified expression cannot be formulated.
\end{Remark}



\end{document}